\documentclass[aps,prl,twocolumn,amsmath,amsfonts,amssymb,floatfix,superscriptaddress]{revtex4-2}
\usepackage{epsfig,subfigure}
\usepackage{bm}
\usepackage{color,soul,xcolor}
\usepackage{hyperref}
\usepackage{wrapfig}
\usepackage{lipsum}
\hypersetup{colorlinks=false,linkcolor=black}
\usepackage[left]{lineno}
\begin{document}

\title{Site-Selective Spin Cancellation and Strain-Tunable Surface Spin Texture in ZrTe$_5$}
\author{Wen-Shin Lu}
\affiliation{Stanford Institute for Materials and Energy Sciences, 
SLAC National Accelerator Laboratory, 2575 Sand Hill Road, Menlo Park, California 94025, USA}
\affiliation{Department of Material Science, Stanford University, Stanford, California 94305, USA}

\author{Erin Fleck}
\affiliation{Stanford Institute for Materials and Energy Sciences, 
SLAC National Accelerator Laboratory, 2575 Sand Hill Road, Menlo Park, California 94025, USA}
\affiliation{Department of Applied Physics, Stanford University, Stanford, CA 94305, USA}

\author{Cheng Peng}
\affiliation{Stanford Institute for Materials and Energy Sciences, 
SLAC National Accelerator Laboratory, 2575 Sand Hill Road, Menlo Park, California 94025, USA}

\author{Brian Moritz}
\affiliation{Stanford Institute for Materials and Energy Sciences, 
SLAC National Accelerator Laboratory, 2575 Sand Hill Road, Menlo Park, California 94025, USA}

\author{Jonathan A. Sobota}
\affiliation{Stanford Institute for Materials and Energy Sciences, 
SLAC National Accelerator Laboratory, 2575 Sand Hill Road, Menlo Park, California 94025, USA}

\author{Thomas Devereaux}
\email{tpd@stanford.edu}
\affiliation{Stanford Institute for Materials and Energy Sciences, 
SLAC National Accelerator Laboratory, 2575 Sand Hill Road, Menlo Park, California 94025, USA}
\affiliation{Department of Material Science, Stanford University, Stanford, California 94305, USA}
\affiliation{Geballe Laboratory for Advanced Materials, Stanford University, CA 94305, USA}

\date{\today}

\begin{abstract}
The van der Waals material ZrTe$_5$ provides a platform for controlling electronic topology and spin-polarized surface states through strain. Using first-principles calculations combined with Wannier-based surface-state simulations, we investigate the microscopic evolution of the surface spin texture as ZrTe$_5$ approaches a strain-driven transition from a strong to a weak topological insulator. We find a pronounced anisotropy in the physical spin polarization of the surface Dirac state, originating from opposing spin contributions of inequivalent Te sites. While spin contributions along one in-plane direction reinforce one another, those along the orthogonal direction largely cancel. The spin anisotropy decreases substantially under tensile strain, accompanied by increasing spatial delocalization of the surface wavefunction as the bulk gap closes. These results reveal the microscopic role of atomic and orbital degrees of freedom in determining the spin texture of topological surface states and provide predictions for strain-dependent spin-resolved photoemission experiments.

\end{abstract}

\maketitle

\begin{figure}[b]
\includegraphics[width=\columnwidth]{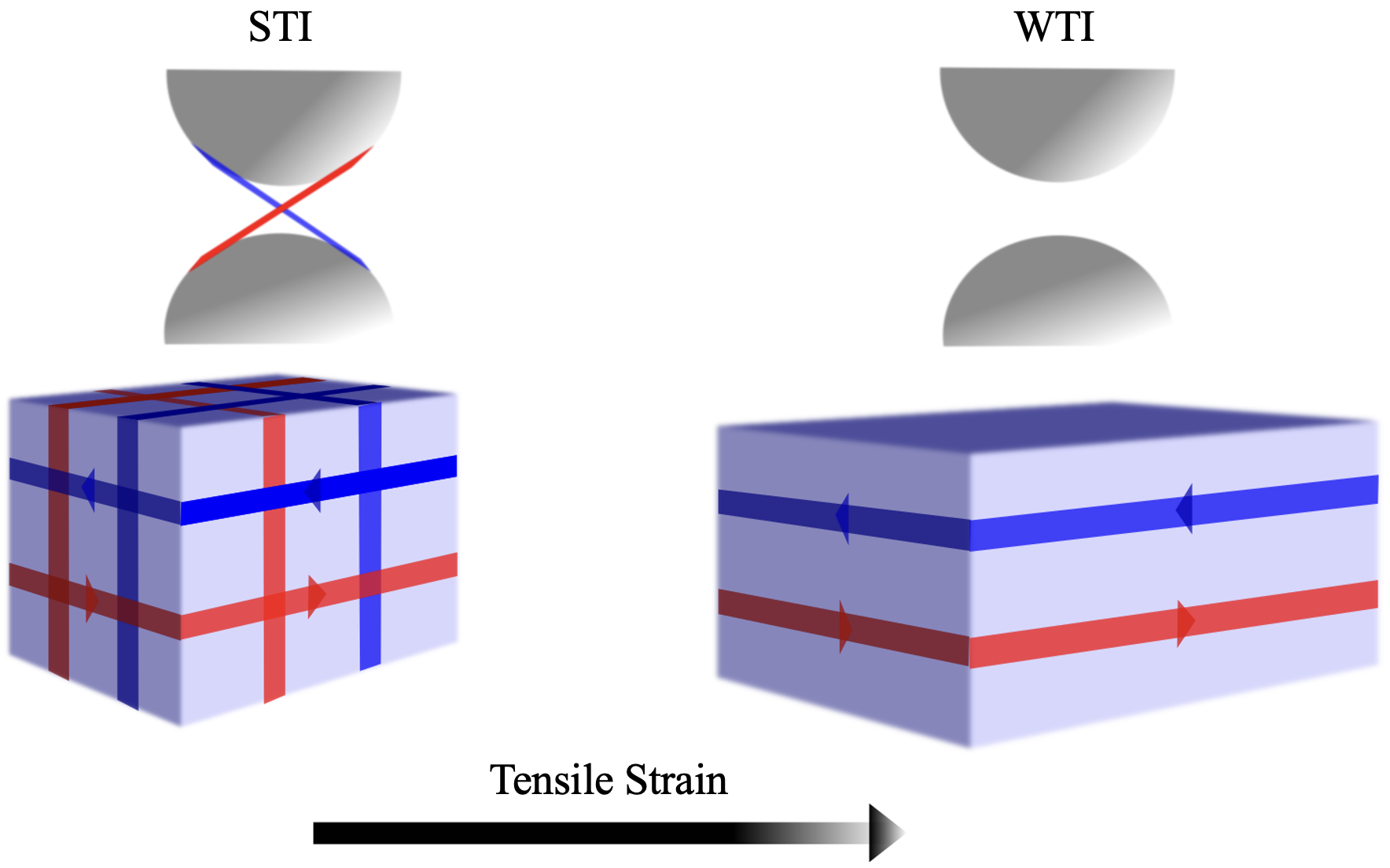}
\caption{\label{fig:PhaseTransition}%
Schematic comparison of an STI (left) and a WTI (right). Tensile strain is applied along lattice constant $a$ throughout our calculations. Red and blue represent electron channels in real space with spin up and down polarization, respectively. In an STI, topologically protected surface states exist on all surfaces. In a WTI, conducting surface states are confined to the side surfaces only, while the top and bottom surfaces remain gapped.}
\end{figure}

Controlling topological phase transitions offers a route to switch electronic boundary states by changing the bulk band topology. The distinction between strong and weak topological phases is encoded in the $Z_2$ indices, with both phases exhibiting symmetry-protected topology but differing in the robustness and surface dependence of their boundary states. A strong topological-insulator (STI) hosts robust helical surface states on any surface and time-reversal-preserving local perturbations cannot disturb electronic transport on the boundaries. Whereas a weak topological-insulator (WTI) supports boundary states only on selected surface terminations~\cite{PhysRevLett.98.106803, PhysRevB.79.195322,PhysRevLett.95.146802,RevModPhys.83.1057}, and is more sensitive to lattice orientation and disorder. Changing between these phases requires a closing and reopening of the bulk gap, often through an intermediate Dirac or Weyl semimetal phase ~\cite{PhysRevB.86.045102}. This raises a central question: how does a time-reversal-protected helical surface state character transform when the bulk topology is tuned from strong to weak?

External control of topological phases has been explored through chemical composition~\cite{doi:10.1126/science.1201607}, temperature~\cite{PhysRevResearch.1.033181,PhysRevLett.120.086401}, pressure~\cite{PhysRevLett.111.155701}, and strain~\cite{Lin2021}. Among these routes, strain is particularly attractive because it directly modifies orbital hybridization and band inversion without introducing chemical doping. Van der Waals materials provide an especially suitable platform for this purpose, because their electronic structures are highly sensitive to lattice parameters and can therefore be effectively tuned by strain. Strain offers not only an approach to control the bulk gap, but also a route to mechanically manipulate spin-polarized topological surface channels.

ZrTe$_5$ is a prototypical example of such structural and electronic tunability. Experiments have reported band gaps ranging from approximately 10 to 80~meV, and both strong- and weak-topological behavior have been discussed depending on sample structure, temperature, and strain conditions~\cite{Zhang2021,PhysRevLett.117.237601,Zhang2017,Xu2024,PhysRevB.95.195119}. Angle-resolved photoemission spectroscopy (ARPES) and scanning tunneling spectroscopy (STS) have reported evidence for an STI phase with surface and bulk states~\cite{PhysRevLett.117.237601}; transport and magnetotransport measurements have inferred strain-driven gap closing and reopening associated with a topological phase transition~\cite{doi:10.1126/sciadv.aav9771,quantumoscillations}; spin-resolved ARPES has visualized quasi-one-dimensional spin-momentum-locked side-surface states in the WTI phase~\cite{Zhang2021}; and first-principles calculations have predicted a STI--Dirac-semimetal--WTI transition as lattice parameters are varied~\cite{PhysRevX.4.011002,Fan2017}. However, the microscopic evolution of the spin-resolved surface wavefunction across the strain-driven transition remains less directly established.

In this work, we use first-principles calculations combined with Wannier-based surface-state simulations to track the bulk and boundary electronic structure of strained ZrTe$_5$. By varying the lattice constant along the crystallographic {\it a} direction, we find a continuous evolution from an STI to a WTI through a gapless Dirac-semimetal critical point. The transition is accompanied by the closing and reopening of the bulk gap, the disappearance of the (010) surface Dirac cone in the WTI regime. Spin-polarized slab calculations reveal helical spin-momentum locking in the STI phase under strain and show strain-dependent anisotropy of surface spin-polarization. The extension of surface state is highly associated with band gap size. These results provide a microscopic picture of strain-controlled topological state switching in ZrTe$_5$, connecting bulk topology, surface-state localization, and spin texture within a single framework.

\begin{figure}[b]

\includegraphics[width=\columnwidth]{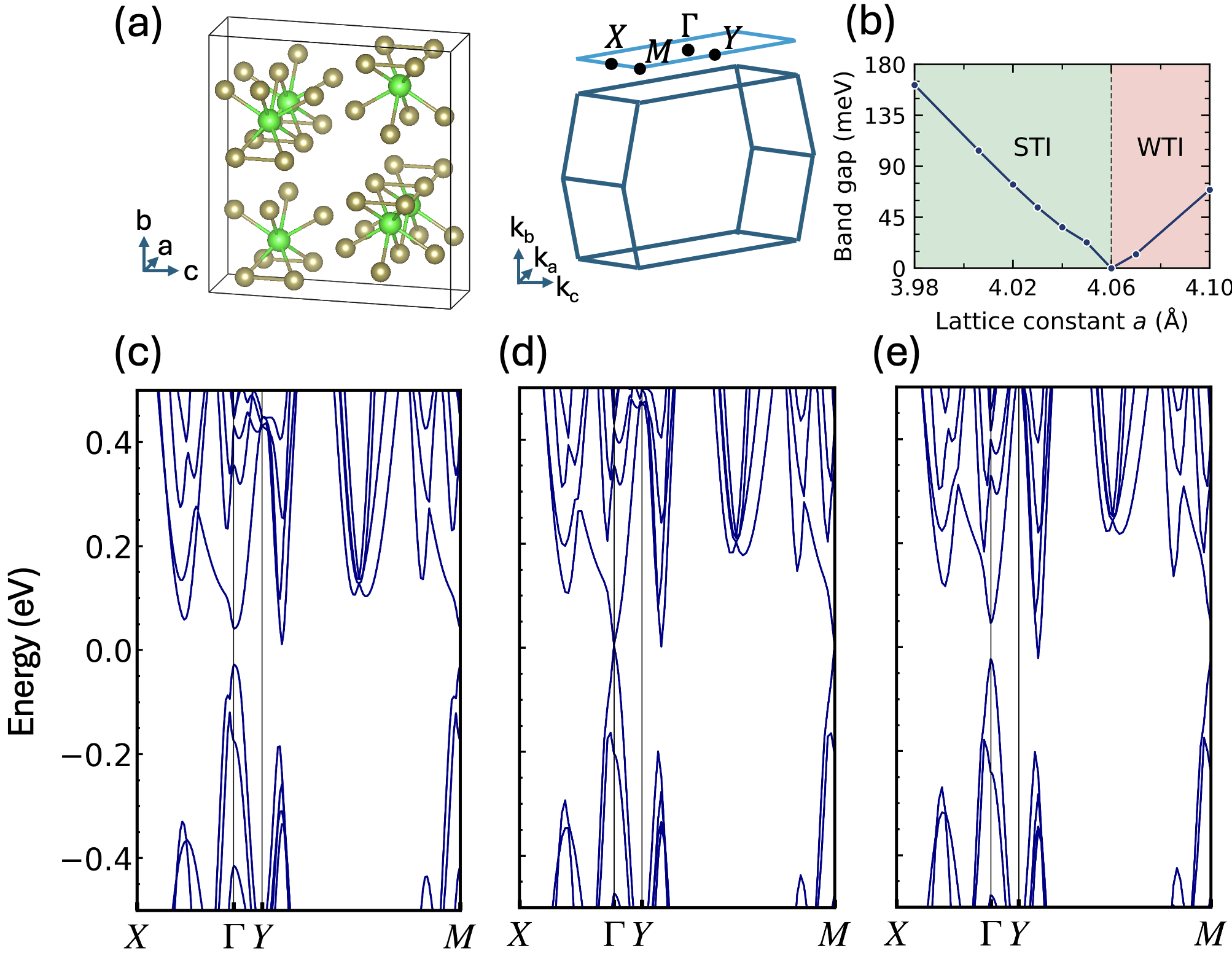}
\caption{\label{fig:BZ-BulkBand}%
(a) Crystal structure of ZrTe$_5$ in the orthorhombic $Cmcm$ space group, and the selected high-symmetry path in the first Brillouin zone. (b) Evolution of the bullk band gap as a function of the lattice constant $a$. (c--e) Bulk band structures of the STI phase ($a=4.025$\AA), Dirac semimetal phase ($a=4.06$\AA), and WTI phase ($a=4.1$\AA), respectively.}
\end{figure}

The bulk ZrTe$_5$ crystallizes in the layered orthorhombic structure with space group $Cmcm$. Crossed trigonal prismatic ZrTe$_3$ chains run along the crystallographic $a$ direction and are linked along the $c$-axis by parallel zig-zag chains of Te atoms, as shown in Fig.~\ref{fig:BZ-BulkBand}(a) together with the corresponding Brillouin zone. The bulk van der Waals stacking is along the $b$ axis. We begin from a reference structure with lattice parameters $a=4.025$~\AA, $b=14.59$~\AA, $c=13.732$~\AA, and $\alpha,\beta,\gamma=90^{\circ}$, which yields an STI phase with a bulk gap of $69.6~\text{meV}$ from our calculations in Fig.~\ref{fig:BZ-BulkBand}(b). 

To examine the strain-driven evolution, we vary the uniaxial lattice constant along the $a$ direction and keep $b$ and $c$ unchanged since uniaxial strain is sufficient to see a phase transition between the STI and WTI in ZrTe$_5$. The electronic band structures were calculated using density functional theory within the Perdew--Burke--Ernzerhof (PBE) generalized-gradient approximation~\cite{PhysRevLett.77.3865}, as implemented in the Vienna \textit{ab initio} Simulation Package (VASP)~\cite{PhysRevB.54.11169,KRESSE199615}. The projector augmented-wave (PAW) method~\cite{PhysRevB.50.17953} was employed with a plane-wave kinetic-energy cutoff of 520~eV. Van der Waals interactions were included during structural relaxation using the zero-damping DFT-D3 correction of Grimme~\cite{10.1063/1.3382344}. To model pristine and strained ZrTe$_5$, atomic positions were relaxed at fixed lattice parameters for each strain value, with internal coordinates relaxed until the maximum residual force was below 0.01~eV/\AA, with the total energy converged to $10^{-6}$~eV. Self-consistent calculations were performed using an $8\times8\times5$ $k$-point mesh, and spin-orbit coupling (SOC) was included in all calculations. 
Figures~\ref{fig:BZ-BulkBand}(b--d) 
show the closing and reopening of the band gap in ZrTe$_5$ as we vary the lattice parameter along the $a$ direction.

\begin{figure}
\includegraphics[width=1.0\columnwidth]{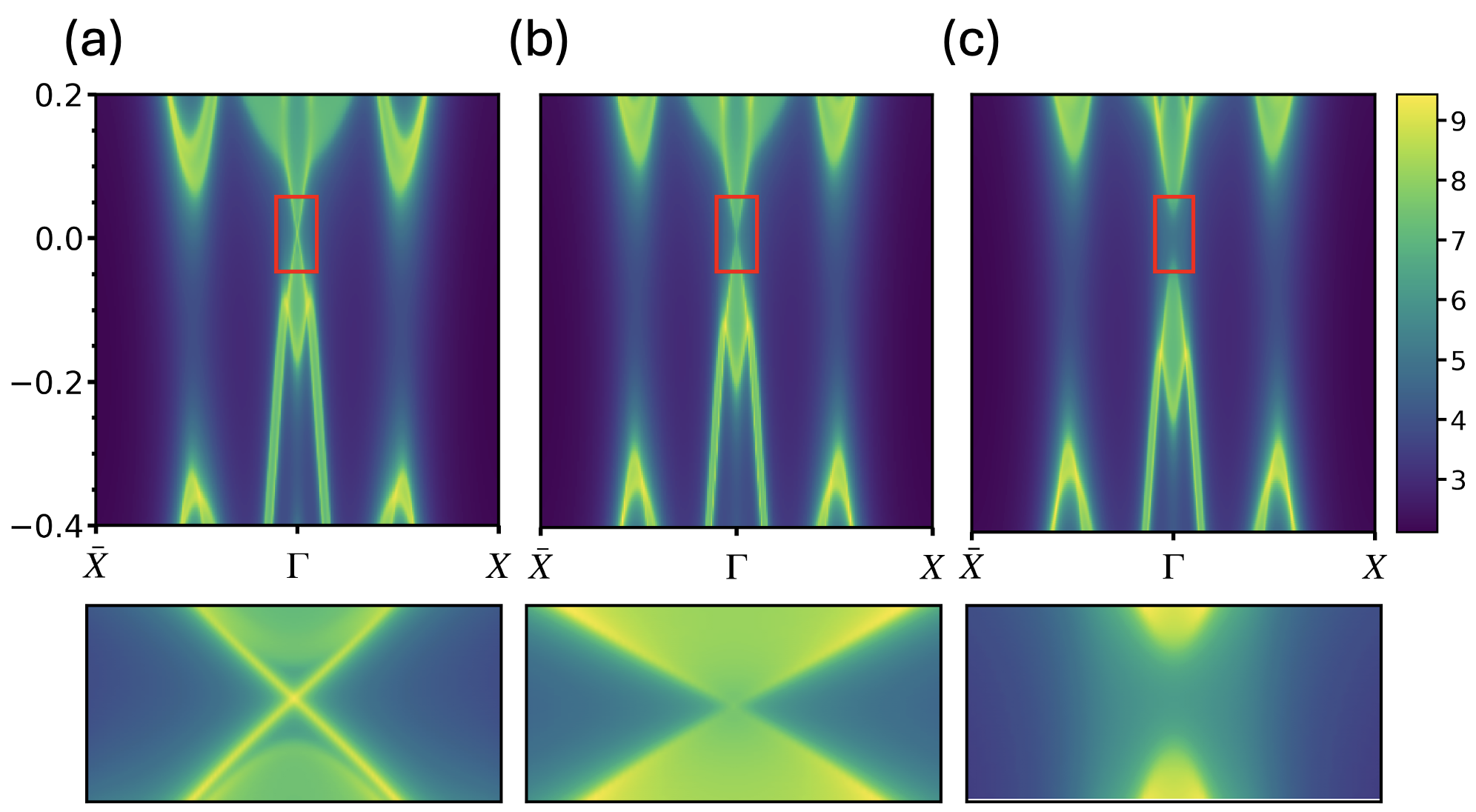}
\caption{\label{fig:SurfaceSpectrum}%
Surface state spectra calculated using surface Green's functions for the 10-layer semi-infinite system on the (010) surface. The greener colours represent higher LDOS. The dark blue is zero LDOS. Results are shown for the STI, Dirac semimetal, and WTI phases along the high-symmetry paths
$\bar{X}$--$\Gamma$--$X$.} 
\end{figure}

Both the STI and WTI phases have open band gaps; whereas in between these two phases, the band gap approaches zero and bulk ZrTe$_5$ enters a Dirac semimetal phase. The extracted gap size as a function of the lattice parameter $a$ is provided in Fig.~\ref{fig:BZ-BulkBand}(b). This strain-driven evolution of the bulk band structure is consistent with previous studies of topological phase transitions in ZrTe$_5$~\cite{PhysRevLett.117.237601}. Note that the minimum gap we obtained in proximity to the critical point is 1.4~meV ($a=4.06$~\AA), separating the STI and WTI regimes. The bulk band gap progressively decreases with increasing
lattice parameter $a$ and nearly closes at the topological
phase transition between the STI and WTI phases. Here, we define the near-critical structure as $a=4.06$~\AA~in our calculations in the surface state calculations of Fig.~\ref{fig:SurfaceSpectrum}, providing a visual of the Dirac semimetal behavior.

To confirm that the gap closing and reopening correspond to a change in bulk topology, we compute the $Z_2$ invariants of the six time-reversal-invariant planes $k_i = 0$, $0.5$ ($i = 1, 2, 3$), where $k_1$, $k_2$, and $k_3$ correspond to the reciprocal directions parallel to the conventional crystallographic $a$, $b$, and $c$ axes, respectively. Each plane is defined by fixing one momentum coordinate, and its $Z_2$ invariant characterizes the topology of the occupied electronic states within that two-dimensional momentum-space slice. The strong index $\nu_0$ distinguishes strong and weak topological insulating phases, while the weak indices $(\nu_1\nu_2\nu_3)$ characterize the topology associated with the reciprocal lattice directions. The phase on the top surface of the nearly critical point has $\nu_0 = 1$ with weak indices $(\nu_1 \nu_2 \nu_3) = (110)$, identifying it as an STI. Across the critical point, 
after the band gap reopens, $\nu_0 = 0$ with $(\nu_1 \nu_2 \nu_3) = (110)$, indicating a weak topological insulating phase that can be understood in terms of stacked two-dimensional quantum spin Hall layers. Thus the strain induced gap closing marks a change in the $Z_2$ topology rather than an accidental band-gap minimum. In this calculation, maximally localized Wannier functions (MLWFs) were constructed using the Wannier90 package~\cite{Pizzi_2020}, with projections chosen to describe the Zr-$d$ and Te-$p$ orbital characters near the Fermi level. A total of 160 MLWFs were included in the Wannier basis. The resulting Wannier tight-binding Hamiltonian was used in WannierTools~\cite{Pizzi_2020} to calculate slab band structures, $Z_2$ indices, and surface spectral functions. 

Next, we examine how the bulk topological transition is reflected in the surface spectrum. Surface states are computed for the (010) termination, perpendicular to the van der Waals stacking direction ($b$ direction), using a Wannier tight-binding Hamiltonian and the iterative surface Green's-function method in WannierTools~\cite{Pizzi_2020}. The imaginary part of the surface Green's function gives the surface local density of states (LDOS), from which the surface-state dispersion is obtained. As shown in Fig.~\ref{fig:SurfaceSpectrum}(a), the STI phase hosts a single Dirac-cone surface state near $\Gamma$ on the (010) surface, with linearly dispersing bands crossing the bulk gap. Near the critical lattice constant [a $\approx$ 4.06 $\AA$, Fig.~\ref{fig:SurfaceSpectrum}(b)], the surface spectrum approaches the nearly gapless bulk states, consistent with the STI–WTI topological phase transition discussed in Fig. 2(c). 
The surface spectrum overlaps with the nearly gapless bulk spectrum and 
the gradual decay of spectral weight from the surface toward the bulk in Fig.~\ref{fig:SurfaceSpectrum}(b) indicates that the spatial extent of the surface state wavefunction becomes broad and less separated from the bulk state as the bulk gap closes. In the WTI phase [Fig.~\ref{fig:SurfaceSpectrum}(c)], no symmetry protected Dirac cone appears at the Fermi level on the (010) surface, and the surface spectrum is gapped by $\sim\!0.1$~eV. On the (001) surface, side surface state emerges cross the Fermi level as expected (see Fig. S1 in the Supplementary Material~\cite{SM}). This behavior is consistent with the surface-orientation dependence of a weak topological insulator, rather than with a topologically trivial phase. We also examined a different high-symmetry path ($\bar{Y}$--$\Gamma$--$Y$) and confirm the same essential features. 

To further characterize the spin and momentum dependence of the topologically non-trivial surface state, we carried out spin-polarized projected spectrum calculations. In the STI phase, the surface states exhibit spin-momentum locking: spins are coupled to momentum and have tangential spin texture around the Dirac cone in the high-symmetry path. 
\begin{figure}
    \centering
    \includegraphics[width=1.0\linewidth]{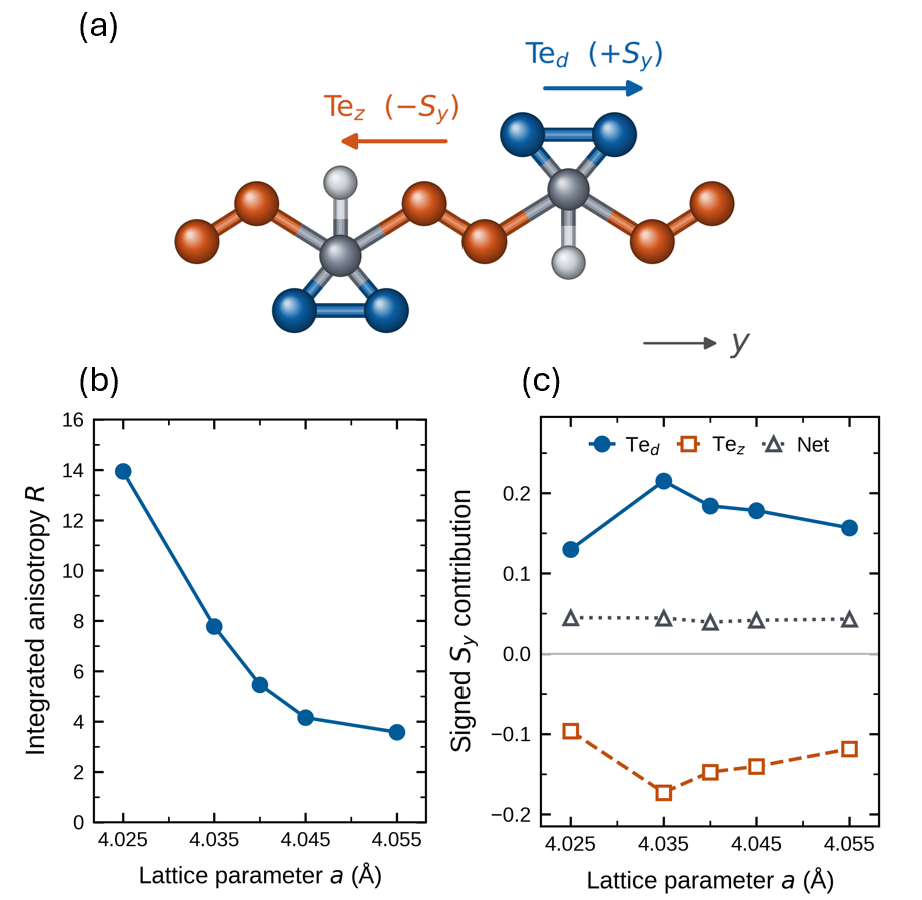}
    \caption{Microscopic origin and strain dependence of the surface spin anisotropy in ZrTe\(_5\). (a) Schematic illustration of the opposing \(S_y\) contributions from the dimer (Te\(_d\), blue) and zigzag (Te\(_z\), orange) sites within a single surface layer. The arrows indicate the relative signs of the spin contributions. (b) Integrated in-plane spin anisotropy ratio as a function of the lattice parameter \(a\). (c) Contributions to \(S_y\) from Te\(_d\) (blue circles) and Te\(_z\) (orange squares), along with the net \(S_y\) from all atomic sites (gray triangles). The opposing contributions from the two Te sublattices largely cancel, resulting in a small net \(S_y\). All contributions are normalized by the total surface spectral weight and evaluated at \(E-E_F=0.1\) eV.}
    \label{fig:orbital}
\end{figure}
The spin points along $-\hat{y}$ on
the positive $k_x$ axis and along $+\hat{x}$ on the positive
$k_y$ axis, illustrating its clockwise helicity relative to the momentum
when viewed from $+\hat{z}$. As the momentum encircles
around $\Gamma$, the spin
direction rotates once in the surface plane. The maximum magnitude of $S_x$ is
about eight times that of $S_y$.
Specifically, spin polarization is reversed between momentum $-k_x$ and $+k_x$, as shown in Fig.~\ref{fig:ZT_BiSe_spin}(c), and the spin polarization, or helicity, is reversed between the top and bottom surfaces, confirming the helical character expected for a time-reversal-protected topological surface state. 

To investigate the microscopic origin of the anisotropic spin texture in
ZrTe$_5$, we analyzed the surface spin spectrum by decomposing the
contributions from inequivalent atomic sites, focusing on the dimer
(Te$_d$) and zigzag (Te$_z$) sites, as illustrated in
Fig.~\ref{fig:orbital}(a). To quantify the strain dependence of the
in-plane spin anisotropy, we define the integrated anisotropy ratio as
\[
R=\frac{\sum_{\mathbf{k}}|S_x(\mathbf{k})|}
{\sum_{\mathbf{k}}|S_y(\mathbf{k})|},
\]
where $S_\alpha(\mathbf{k})$ denotes the surface spin spectral density summed over all atomic sites and orbitals. As shown in Fig.~\ref{fig:orbital}(b), $R$ decreases from 13.9 to 3.6 as the lattice constant $a$ increases from 4.025 to 4.055~\AA{}. This reduction in $R$ indicates that the surface spin
texture becomes less anisotropic while remaining predominantly
polarized along the $x$ direction. The site-resolved analysis in Fig.~\ref{fig:orbital}(c) reveals that the spin-polarization contribution of Te$_d$ and Te$_z$ sites to $S_y$ is largely canceled within the strain range. Consequently, the net $S_y$ remains small and nearly independent of strain. However, their contributions to $S_x$ reinforce each other [Fig.~S2(b)]. As a result, the reduction in the integrated spin anisotropy
is mostly led by the weakening of $S_x$, which is primarily associated with Te $p_x$ orbital. Further details of the site- and orbital-resolved analysis are provided in the Supplemental Material.

In the STI phase,  the surface state hybridizes more strongly with the bulk states, consistent with the closing of the bulk gap. In the WTI phase, due to translational symmetry breaking, the system remains an ordinary insulator on the (010) surface without a surface state. The spectrum is consistent with the bulk band structure and spins of the bulk bands no longer strictly locked by momentum, but the spin polarization of the bulk bands still exists due to spin-orbital coupling.

\begin{figure}
    \centering
    \includegraphics[width=1.0\linewidth]{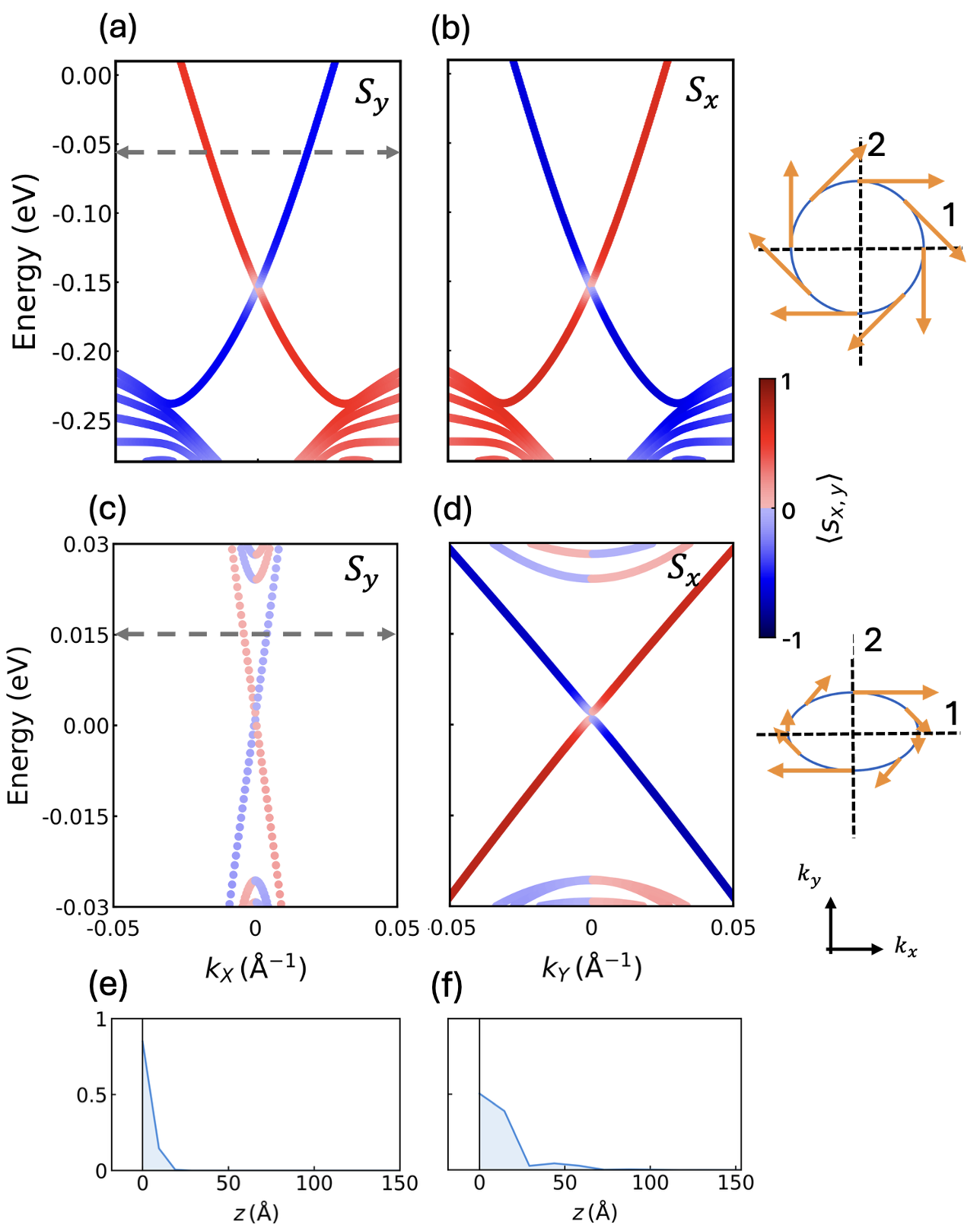}
    \caption{Comparison of the spin polarization along the $X$ and $Y$ high-symmetry path, in ZrTe$_5$ and Bi$_2$Se$_3$. (a, c) $S_y$ along 1($k_x$) high-symmetry path, and (b, d) $S_x$ along 2($k_y$) high-symmetry path in schematic diagrams for (a, b) Bi$_2$Se$_3$ and (c,d) ZrTe$_5$, respectively. The two materials exhibit markedly different \(S_x\) spin textures. The elliptical Fermi contour in momentum space of ZrTe$_5$ reflects its different lattice constants along the $a$ and $c$ directions. The gray arrows in panels (a) and (c) indicate the energy levels at which the Fermi contours are taken. (e, f) are top surface-state at the Dirac point spatial extension along the stacking direction for Bi$_2$Se$_3$ and ZrTe$_5$, respectively.}
    \label{fig:ZT_BiSe_spin}
\end{figure}

An interesting distinction emerges in Fig.~\ref{fig:ZT_BiSe_spin} between ZrTe$_5$ and Bi$_2$Se$_3$, a prototypical topological insulator~\cite{Zhang2009,Xia2009}. In Bi$_2$Se$_3$, the x- and y-spin polarizations reach comparable maximum magnitudes (up to $\sim0.63$) and reverse sign across the $\Gamma$ point, consistent with spin-momentum locking. In ZrTe$_5$, by contrast, at 15 meV, S$_y$ is strongly suppressed [Fig.~\ref{fig:ZT_BiSe_spin}(c)], reaching only $\sim0.07$ along $\Gamma-X$, while $S_x$ reaches a maximum of $\sim0.704$ along $\Gamma-Y$ considerably larger than $S_y$. Overall, the spin-polarization in ZrTe$_5$ is both lower in magnitude and more asymmetric between components than in Bi$_2$Se$_3$. The reduced and asymmetric spin polarization in ZrTe$_5$ relative to Bi$_2$Se$_3$ likely reflects different crystal symmetry. The crystal symmetry differs fundamentally between the two systems: Bi$_2$Se$_3$ possesses trigonal $D_{3d}$ symmetry. The three-fold rotation axis enforces equivalence between the in-plane spin components, consistent with the near-equal S$_x$ and S$_y$ magnitudes (up to $\sim 0.63$) near the Dirac point. ZrTe$_5$, by contrast, is orthorhombic with a quasi-one-dimensional chain structure along the $b$-axis and lacks this rotational constraint\cite{PhysRevB.85.075404}, accounting for the pronounced S$_x$/S$_y$ asymmetry. 
Fig.~\ref{fig:ZT_BiSe_spin}(e) shows the rapid decay away from the top surface in Bi$_2$Se$_3$, which represents the localization of surface state. In contrast, the surface state in ZrTe\(_5\) extends deeper into the slab, with a smaller probability concentrated in the top layer [Fig.~\ref{fig:ZT_BiSe_spin}(f)]. This weaker surface localization may contribute to the reduced spin-polarized spectral weight near the surface of ZrTe\(_5\) compared with Bi\(_2\)Se\(_3\).
\begin{figure}
    \centering
    \includegraphics[width=1\linewidth]{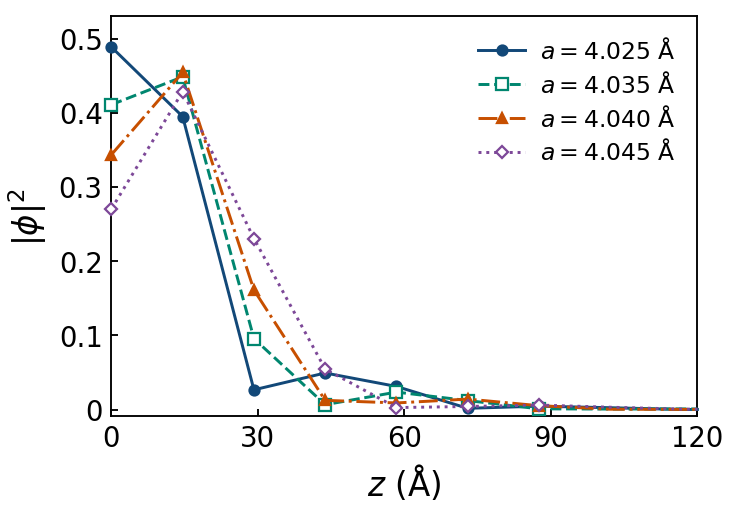}
    \caption{Layer-resolved probability distribution of the surface states at the Dirac point for different 
in-plane lattice parameters $a$.}
    \label{fig:lattice_phi}
\end{figure}
To investigate the evolution of surface-state localization upon approaching the topological phase transition, we calculated the layer-resolved probability distribution of the surface states at the Dirac point [Fig.~\ref{fig:lattice_phi}]. As the lattice parameter \(a\) increases from 4.025 to 4.045~\AA, the direct bulk band gap at \(\Gamma\) decreases from 69.6 to 29.6 meV, accompanied by a pronounced redistribution of the surface-state probability toward the slab interior. The probability associated with the outermost layer decreases from approximately 49\% to 27\%, while that of the third layer increases from 2.7\% to 23.1\%. Meanwhile, the second-layer probability remains relatively unchanged. The mean localization depth increases from 11.3 to 16.7~\AA, indicating that the surface states progressively delocalize.

The layer-resolved probability distributions are calculated to reveal an oscillatory decay into the bulk (Fig. S5). Interestingly, despite the substantial reduction in the bulk band gap, the asymptotic decay length fit from the exponential envelope remains approximately 33-35~\AA, whereas the oscillation period increases from 2.9 to 4.9 slab layers. To understand this behavior, we consider a low-energy
Dirac Hamiltonian incorporating a quadratic correction to the Dirac mass along the surface normal,
\begin{equation}
H(k_z)=\hbar v_\perp k_z\Gamma_1+
(m+B_z k_z^2)\Gamma_2,
\end{equation}
where $m$, $v_\perp$, and $B_z$ denote the Dirac mass, perpendicular Dirac velocity, and quadratic coefficient, respectively, and $\Gamma_1$ and $\Gamma_2$ are Dirac matrices satisfying $\{\Gamma_i,\Gamma_j\}=2\delta_{ij}I$. In the oscillatory regime,
$4B_z|m|>(\hbar v_\perp)^2$, the wavefunction decay length $\xi$ and the probability oscillation period
$\Lambda$ are given by
\begin{equation}
\xi=\frac{2B_z}{\hbar v_\perp}, \qquad
\Lambda=\frac{2\pi B_z}
{\sqrt{4B_z|m|-(\hbar v_\perp)^2}}.
\end{equation}

These expressions indicate that the decay length is independent of the Dirac mass for fixed $B_z$ and $v_\perp$, whereas the oscillation period increases as the bulk gap narrows. Using parameters extracted from the bulk Wannier Hamiltonian, the model predicts an increase in the oscillation period from 3.07 to 5.07 slab layers, in close agreement with our slab calculations. The increasing oscillation period accounts for the redistribution of surface-state probability toward the slab interior and the resulting increase in the mean localization depth. Further details are provided in the Supplemental Material.
The perpendicular Dirac velocity obtained from the bulk Wannier Hamiltonian also exhibits only a weak strain dependence, remaining close to \(4.9\times10^4\) m/s. These results are consistent with the interference of evanescent modes with complex wave vectors, which gives rise to an oscillatory spatial profile~\cite{Shan2010EffectiveCM,PhysRevB.81.041307}. The increase in the mean localization depth therefore primarily reflects a redistribution of probability among the near-surface layers, while the asymptotic decay rate remains nearly unchanged. The redistribution of the surface-state wavefunction toward the bulk raises the question of whether the observed reduction in $S_x$ originates from a weakening of the local spin polarization or a redistribution of the spin-polarized spectral weight. We found that the local spin polarization within the first three layers remains nearly unchanged. Consequently, the spin-polarized weight in the top layer decreases primarily through the redistribution of the surface-state wave function. These results suggest that the increasing penetration of the surface states contributes to the reduction in the surface-projected spin spectral weight as the system approaches the topological phase transition.

Together, these results establish the sequence of the strain-driven topological phase transition in ZrTe$_5$ as a function of the lattice constant $a$. Uniaxial strain modifies the bulk band inversion and drives a closing and reopening of the bulk gap. The gap exhibits a valley-like dependence on $a$, reaching a minimum near $a=4.06$~\AA, which marks the Dirac-semimetal critical point separating the strong- and weak-topological-insulator regimes. Upon approaching topological phase transition from STI toward Dirac-semimetal, the spin anisotropy becomes weaker, and the surface wavefunction tends to spatially extend. Across this critical point, the strong $Z_2$ indices change from STI to WTI, the protected $(010)$ surface Dirac cone is removed and trivial spin texture appears. Interestingly, the increasing mean localization depth is accompanied by a nearly strain-independent exponential decay length and an increasing spatial oscillation period, highlighting the importance of multiple evanescent modes in determining the surface-state profile. As a complementary model perspective, the same topological transition can be understood in terms of an effective tight-binding description in which tuning the Dirac mass or spin-orbit-coupling strength drives the system across the phase boundary~\cite{Jozwiak2016}. 
These results demonstrate how atomic-scale spin cancellation and spatial redistribution of the surface wavefunction govern the spin-polarized spectral weight near a topological phase transition, providing experimentally testable predictions for strain-dependent spin-resolved photoemission.
\section{Acknowledgment}
This work was supported by the U.S. Department of Energy, Office of Basic Energy Sciences, Division of Materials Sciences and Engineering, award number DE-SCL0000172. This research used resources of the National Energy Research Scientific Computing Center, a DOE Office of Science User Facility supported by the Office of Science of the U.S. Department of Energy under Contract No. DE-AC02-05CH11231 using NERSC award BES-ERCAP0034968. SLAC National Accelerator Laboratory is supported by the U.S. Department of Energy, Office of Science, Office of Basic Energy Sciences under Contract No. DE-AC0276SF00515.

\bibliographystyle{unsrt}
\bibliography{references}

@article{
doi:10.1126/science.1201607,
author = {Su-Yang Xu  and Y. Xia  and L. A. Wray  and S. Jia  and F. Meier  and J. H. Dil  and J. Osterwalder  and B. Slomski  and A. Bansil  and H. Lin  and R. J. Cava  and M. Z. Hasan },
title = {Topological Phase Transition and Texture Inversion in a Tunable Topological Insulator},
journal = {Science},
volume = {332},
number = {6029},
pages = {560-564},
year = {2011},
doi = {10.1126/science.1201607},
URL = {https://www.science.org/doi/abs/10.1126/science.1201607},
eprint = {https://www.science.org/doi/pdf/10.1126/science.1201607}}

@article{RevModPhys.83.1057,
  title = {Topological insulators and superconductors},
  author = {Qi, Xiao-Liang and Zhang, Shou-Cheng},
  journal = {Rev. Mod. Phys.},
  volume = {83},
  issue = {4},
  pages = {1057--1110},
  numpages = {0},
  year = {2011},
  month = {Oct},
  publisher = {American Physical Society},
  doi = {10.1103/RevModPhys.83.1057},
  url = {https://link.aps.org/doi/10.1103/RevModPhys.83.1057}
}

@article{PhysRevResearch.1.033181,
  title = {Unraveling the topology of ${\mathrm{ZrTe}}_{5}$ by changing temperature},
  author = {Monserrat, Bartomeu and Narayan, Awadhesh},
  journal = {Phys. Rev. Res.},
  volume = {1},
  issue = {3},
  pages = {033181},
  numpages = {6},
  year = {2019},
  month = {Dec},
  publisher = {American Physical Society},
  doi = {10.1103/PhysRevResearch.1.033181},
  url = {https://link.aps.org/doi/10.1103/PhysRevResearch.1.033181}
}

@article{PhysRevLett.120.086401,
  title = {Temperature-Induced Topological Phase Transition in HgTe Quantum Wells},
  author = {Kadykov, A. M. and Krishtopenko, S. S. and Jouault, B. and Desrat, W. and Knap, W. and Ruffenach, S. and Consejo, C. and Torres, J. and Morozov, S. V. and Mikhailov, N. N. and Dvoretskii, S. A. and Teppe, F.},
  journal = {Phys. Rev. Lett.},
  volume = {120},
  issue = {8},
  pages = {086401},
  numpages = {5},
  year = {2018},
  month = {Feb},
  publisher = {American Physical Society},
  doi = {10.1103/PhysRevLett.120.086401},
  url = {https://link.aps.org/doi/10.1103/PhysRevLett.120.086401}
}

@article{PhysRevLett.111.155701,
  title = {Signatures of a Pressure-Induced Topological Quantum Phase Transition in BiTeI},
  author = {Xi, Xiaoxiang and Ma, Chunli and Liu, Zhenxian and Chen, Zhiqiang and Ku, Wei and Berger, H. and Martin, C. and Tanner, D. B. and Carr, G. L.},
  journal = {Phys. Rev. Lett.},
  volume = {111},
  issue = {15},
  pages = {155701},
  numpages = {5},
  year = {2013},
  month = {Oct},
  publisher = {American Physical Society},
  doi = {10.1103/PhysRevLett.111.155701},
  url = {https://link.aps.org/doi/10.1103/PhysRevLett.111.155701}
}

@article{Lin2021,
  author    = {Lin, Chun and Ochi, Masayuki and Noguchi, Ryo and Kuroda, Kenta and Sakoda, Masahito and Nomura, Atsushi and Tsubota, Masakatsu and Zhang, Peng and Bareille, Cedric and Kurokawa, Kifu and Arai, Yosuke and Kawaguchi, Kaishu and Tanaka, Hiroaki and Yaji, Koichiro and Harasawa, Ayumi and Hashimoto, Makoto and Lu, Donghui and Shin, Shik and Arita, Ryotaro and Tanda, Satoshi and Kondo, Takeshi},
  title     = {Visualization of the strain-induced topological phase transition in a quasi-one-dimensional superconductor {TaSe$_3$}},
  journal   = {Nature Materials},
  year      = {2021},
  volume    = {20},
  number    = {8},
  pages     = {1093--1099},
  month     = aug,
  issn      = {1476-4660},
  doi       = {10.1038/s41563-021-01004-4},
  url       = {https://doi.org/10.1038/s41563-021-01004-4},
}

@article{Jozwiak2016,
  author  = {Jozwiak, Chris and Sobota, Jonathan A. and Gotlieb, Kenneth
             and Kemper, Alexander F. and Rotundu, Costel R. and Birgeneau, Robert J.
             and Hussain, Zahid and Lee, Dung-Hai and Shen, Zhi-Xun and Lanzara, Alessandra},
  title   = {Spin-polarized surface resonances accompanying topological surface state formation},
  journal = {Nature Communications},
  year    = {2016},
  volume  = {7},
  number  = {1},
  pages   = {13143},
  doi     = {10.1038/ncomms13143},
}

@article{
doi:10.1126/sciadv.aav9771,
author = {Joshua Mutch  and Wei-Chih Chen  and Preston Went  and Tiema Qian  and Ilham Zaky Wilson  and Anton Andreev  and Cheng-Chien Chen  and Jiun-Haw Chu },
title = {Evidence for a strain-tuned topological phase transition in ZrTe<sub>5</sub>},
journal = {Science Advances},
volume = {5},
number = {8},
pages = {eaav9771},
year = {2019},
doi = {10.1126/sciadv.aav9771},
URL = {https://www.science.org/doi/abs/10.1126/sciadv.aav9771},
eprint = {https://www.science.org/doi/pdf/10.1126/sciadv.aav9771}}

@article{PhysRevB.86.045102,
  title = {Strong side of weak topological insulators},
  author = {Ringel, Zohar and Kraus, Yaacov E. and Stern, Ady},
  journal = {Phys. Rev. B},
  volume = {86},
  issue = {4},
  pages = {045102},
  numpages = {11},
  year = {2012},
  month = {Jul},
  publisher = {American Physical Society},
  doi = {10.1103/PhysRevB.86.045102},
  url = {https://link.aps.org/doi/10.1103/PhysRevB.86.045102}
}

@article{Fan2017,
  author  = {Fan, Zongjian and Liang, Qi-Feng and Chen, Y. B. and Yao, Shu-Hua and Zhou, Jian},
  title   = {Transition between strong and weak topological insulator in {ZrTe}$_5$ and {HfTe}$_5$},
  journal = {Scientific Reports},
  year    = {2017},
  volume  = {7},
  number  = {1},
  pages   = {45667},
  doi     = {10.1038/srep45667},
}

@article{PhysRevLett.98.106803,
  title = {Topological Insulators in Three Dimensions},
  author = {Fu, Liang and Kane, C. L. and Mele, E. J.},
  journal = {Phys. Rev. Lett.},
  volume = {98},
  issue = {10},
  pages = {106803},
  numpages = {4},
  year = {2007},
  month = {Mar},
  publisher = {American Physical Society},
  doi = {10.1103/PhysRevLett.98.106803},
  url = {https://link.aps.org/doi/10.1103/PhysRevLett.98.106803}
}

@article{PhysRevB.79.195322,
  title = {Topological phases and the quantum spin Hall effect in three dimensions},
  author = {Roy, Rahul},
  journal = {Phys. Rev. B},
  volume = {79},
  issue = {19},
  pages = {195322},
  numpages = {5},
  year = {2009},
  month = {May},
  publisher = {American Physical Society},
  doi = {10.1103/PhysRevB.79.195322},
  url = {https://link.aps.org/doi/10.1103/PhysRevB.79.195322}
}

@article{PhysRevLett.95.146802,
  title = {${Z}_{2}$ Topological Order and the Quantum Spin Hall Effect},
  author = {Kane, C. L. and Mele, E. J.},
  journal = {Phys. Rev. Lett.},
  volume = {95},
  issue = {14},
  pages = {146802},
  numpages = {4},
  year = {2005},
  month = {Sep},
  publisher = {American Physical Society},
  doi = {10.1103/PhysRevLett.95.146802},
  url = {https://link.aps.org/doi/10.1103/PhysRevLett.95.146802}
}

@article{Zhang2021,
  author  = {Zhang, Peng and Noguchi, Ryo and Kuroda, Kenta and Lin, Chun
             and Kawaguchi, Kaishu and Yaji, Koichiro and Harasawa, Ayumi
             and Lippmaa, Mikk and Nie, Simin and Weng, Hongming
             and Kandyba, V. and Giampietri, A. and Barinov, A.
             and Li, Qiang and Gu, G. D. and Shin, Shik and Kondo, Takeshi},
  title   = {Observation and control of the weak topological insulator state in {ZrTe}$_5$},
  journal = {Nature Communications},
  year    = {2021},
  volume  = {12},
  number  = {1},
  pages   = {406},
  doi     = {10.1038/s41467-020-20564-8},
}

@article{PhysRevLett.117.237601,
  title = {{Evidence for a Strong Topological Insulator Phase in ${\mathrm{ZrTe}}_{5}$}},
  author = {Manzoni, G. and Gragnaniello, L. and Aut\`es, G. and Kuhn, T. and Sterzi, A. and Cilento, F. and Zacchigna, M. and Enenkel, V. and Vobornik, I. and Barba, L. and Bisti, F. and Bugnon, Ph. and Magrez, A. and Strocov, V. N. and Berger, H. and Yazyev, O. V. and Fonin, M. and Parmigiani, F. and Crepaldi, A.},
  journal = {Phys. Rev. Lett.},
  volume = {117},
  issue = {23},
  pages = {237601},
  numpages = {5},
  year = {2016},
  month = {Nov},
  publisher = {American Physical Society},
  doi = {10.1103/PhysRevLett.117.237601},
  url = {https://link.aps.org/doi/10.1103/PhysRevLett.117.237601}
}

@article{Zhang2017,
  author  = {Zhang, Yan and Wang, Chenlu and Yu, Li and Liu, Guodong
             and Liang, Aiji and Huang, Jianwei and Nie, Simin and Sun, Xuan
             and Zhang, Yuxiao and Shen, Bing and Liu, Jing and Weng, Hongming
             and Zhao, Lingxiao and Chen, Genfu and Jia, Xiaowen and Hu, Cheng
             and Ding, Ying and Zhao, Wenjuan and Gao, Qiang and Li, Cong
             and He, Shaolong and Zhao, Lin and Zhang, Fengfeng and Zhang, Shenjin
             and Yang, Feng and Wang, Zhimin and Peng, Qinjun and Dai, Xi
             and Fang, Zhong and Xu, Zuyan and Chen, Chuangtian and Zhou, X. J.},
  title   = {Electronic evidence of temperature-induced {Lifshitz} transition and topological nature in {ZrTe}$_5$},
  journal = {Nature Communications},
  year    = {2017},
  volume  = {8},
  number  = {1},
  pages   = {15512},
  doi     = {10.1038/ncomms15512},
}

@article{Xu2024,
  author  = {Xu, Yong-Jie and Cao, Guohua and Li, Qi-Yuan and Xue, Cheng-Long
             and Zhao, Wei-Min and Wang, Qi-Wei and Dou, Li-Guo and Du, Xuan
             and Meng, Yu-Xin and Wang, Yuan-Kun and Gao, Yu-Hang and Jia, Zhen-Yu
             and Li, Wei and Ji, Lianlian and Li, Fang-Sen and Zhang, Zhenyu
             and Cui, Ping and Xing, Dingyu and Li, Shao-Chun},
  title   = {Realization of monolayer {ZrTe}$_5$ topological insulators with wide band gaps},
  journal = {Nature Communications},
  year    = {2024},
  volume  = {15},
  number  = {1},
  pages   = {4784},
  doi     = {10.1038/s41467-024-49197-x},
}

@article{PhysRevB.54.11169,
  title = {Efficient iterative schemes for ab initio total-energy calculations using a plane-wave basis set},
  author = {Kresse, G. and Furthm\"uller, J.},
  journal = {Phys. Rev. B},
  volume = {54},
  issue = {16},
  pages = {11169--11186},
  numpages = {0},
  year = {1996},
  month = {Oct},
  publisher = {American Physical Society},
  doi = {10.1103/PhysRevB.54.11169},
  url = {https://link.aps.org/doi/10.1103/PhysRevB.54.11169}
}

@article{KRESSE199615,
title = {Efficiency of ab-initio total energy calculations for metals and semiconductors using a plane-wave basis set},
journal = {Computational Materials Science},
volume = {6},
number = {1},
pages = {15-50},
year = {1996},
issn = {0927-0256},
doi = {https://doi.org/10.1016/0927-0256(96)00008-0},
url = {https://www.sciencedirect.com/science/article/pii/0927025696000080},
author = {G. Kresse and J. Furthmüller}
}

@article{PhysRevLett.77.3865,
  title = {Generalized Gradient Approximation Made Simple},
  author = {Perdew, John P. and Burke, Kieron and Ernzerhof, Matthias},
  journal = {Phys. Rev. Lett.},
  volume = {77},
  issue = {18},
  pages = {3865--3868},
  numpages = {0},
  year = {1996},
  month = {Oct},
  publisher = {American Physical Society},
  doi = {10.1103/PhysRevLett.77.3865},
  url = {https://link.aps.org/doi/10.1103/PhysRevLett.77.3865}
}

@article{PhysRevB.50.17953,
  title = {Projector augmented-wave method},
  author = {Bl\"ochl, P. E.},
  journal = {Phys. Rev. B},
  volume = {50},
  issue = {24},
  pages = {17953--17979},
  numpages = {0},
  year = {1994},
  month = {Dec},
  publisher = {American Physical Society},
  doi = {10.1103/PhysRevB.50.17953},
  url = {https://link.aps.org/doi/10.1103/PhysRevB.50.17953}
}

@article{10.1063/1.3382344,
    author = {Grimme, Stefan and Antony, Jens and Ehrlich, Stephan and Krieg, Helge},
    title = {A consistent and accurate ab initio parametrization of density functional dispersion correction (DFT-D) for the 94 elements H-Pu},
    journal = {The Journal of Chemical Physics},
    volume = {132},
    number = {15},
    pages = {154104},
    year = {2010},
    month = {04},
    issn = {0021-9606},
    doi = {10.1063/1.3382344},
    url = {https://doi.org/10.1063/1.3382344},
    eprint = {https://pubs.aip.org/aip/jcp/article-pdf/doi/10.1063/1.3382344/15684000/154104_1_online.pdf},
}

@article{Pizzi_2020,
doi = {10.1088/1361-648X/ab51ff},
url = {https://doi.org/10.1088/1361-648X/ab51ff},
year = {2020},
month = {jan},
publisher = {IOP Publishing},
volume = {32},
number = {16},
pages = {165902},
author = {Pizzi, Giovanni and Vitale, Valerio and Arita, Ryotaro and Blügel, Stefan and Freimuth, Frank and Géranton, Guillaume and Gibertini, Marco and Gresch, Dominik and Johnson, Charles and Koretsune, Takashi and Ibañez-Azpiroz, Julen and Lee, Hyungjun and Lihm, Jae-Mo and Marchand, Daniel and Marrazzo, Antimo and Mokrousov, Yuriy and Mustafa, Jamal I and Nohara, Yoshiro and Nomura, Yusuke and Paulatto, Lorenzo and Poncé, Samuel and Ponweiser, Thomas and Qiao, Junfeng and Thöle, Florian and Tsirkin, Stepan S and Wierzbowska, Małgorzata and Marzari, Nicola and Vanderbilt, David and Souza, Ivo and Mostofi, Arash A and Yates, Jonathan R},
title = {Wannier90 as a community code: new features and applications},
journal = {Journal of Physics: Condensed Matter}
}

@article{PhysRevB.95.195119,
  title = {Three-dimensional nature of the band structure of ${\mathrm{ZrTe}}_{5}$ measured by high-momentum-resolution photoemission spectroscopy},
  author = {Xiong, H. and Sobota, J. A. and Yang, S.-L. and Soifer, H. and Gauthier, A. and Lu, M.-H. and Lv, Y.-Y. and Yao, S.-H. and Lu, D. and Hashimoto, M. and Kirchmann, P. S. and Chen, Y.-F. and Shen, Z.-X.},
  journal = {Phys. Rev. B},
  volume = {95},
  issue = {19},
  pages = {195119},
  numpages = {8},
  year = {2017},
  month = {May},
  publisher = {American Physical Society},
  doi = {10.1103/PhysRevB.95.195119},
  url = {https://link.aps.org/doi/10.1103/PhysRevB.95.195119}
}

@article{PhysRevB.85.075404,
  title = {Higher-order contributions to the Rashba-Bychkov effect with application to the Bi/Ag(111) surface alloy},
  author = {Vajna, Sz. and Simon, E. and Szilva, A. and Palotas, K. and Ujfalussy, B. and Szunyogh, L.},
  journal = {Phys. Rev. B},
  volume = {85},
  issue = {7},
  pages = {075404},
  numpages = {7},
  year = {2012},
  month = {Feb},
  publisher = {American Physical Society},
  doi = {10.1103/PhysRevB.85.075404},
  url = {https://link.aps.org/doi/10.1103/PhysRevB.85.075404}
}

@article{PhysRevX.4.011002,
  title = {Transition-Metal Pentatelluride $\mathrm{ZrTe}{}_{5}$ and $\mathrm{HfTe}{}_{5}$: A Paradigm for Large-Gap Quantum Spin Hall Insulators},
  author = {Weng, Hongming and Dai, Xi and Fang, Zhong},
  journal = {Phys. Rev. X},
  volume = {4},
  issue = {1},
  pages = {011002},
  numpages = {8},
  year = {2014},
  month = {Jan},
  publisher = {American Physical Society},
  doi = {10.1103/PhysRevX.4.011002},
  url = {https://link.aps.org/doi/10.1103/PhysRevX.4.011002}
}

@article{quantumoscillations,
  title = {{Strain-tuned topological phase transition and unconventional Zeeman effect in ZrTe$_5$ microcrystals}},
  author = {Gaikwad, A. and Sun, S. and Wang, P. et al. },
  journal = {Commun Mater},
  volume = {3},
  issue = {94},
  year = {2022},
  doi = {https://doi.org/10.1038/s43246-022-00316-5},
}

@article{Shan2010EffectiveCM,
  title   = {Effective continuous model for surface states and thin films of three-dimensional topological insulators},
  author  = {Shan, Wen-Yu and Lu, Hai-Zhou and Shen, Shun-Qing},
  journal = {New Journal of Physics},
  volume  = {12},
  number  = {4},
  pages   = {043048},
  year    = {2010},
  doi     = {10.1088/1367-2630/12/4/043048}
}

@article{PhysRevB.81.041307,
  title = {Oscillatory crossover from two-dimensional to three-dimensional topological insulators},
  author = {Liu, Chao-Xing and Zhang, HaiJun and Yan, Binghai and Qi, Xiao-Liang and Frauenheim, Thomas and Dai, Xi and Fang, Zhong and Zhang, Shou-Cheng},
  journal = {Phys. Rev. B},
  volume = {81},
  issue = {4},
  pages = {041307(R)},
  numpages = {4},
  year = {2010},
  month = {Jan},
  publisher = {American Physical Society},
  doi = {10.1103/PhysRevB.81.041307},
  url = {https://link.aps.org/doi/10.1103/PhysRevB.81.041307}
}

@misc{SM,
  note = {See Supplemental Material at [URL will be inserted by publisher]
          for the surface band structure of the (001) slab}
}

@article{Zhang2009,
  title   = {Topological insulators in Bi2Se3, Bi2Te3 and Sb2Te3 with a single Dirac cone on the surface},
  author  = {Zhang, Haijun and Liu, Chao-Xing and Qi, Xiao-Liang and Dai, Xi and Fang, Zhong and Zhang, Shou-Cheng},
  journal = {Nature Physics},
  volume  = {5},
  number  = {6},
  pages   = {438--442},
  year    = {2009},
  doi     = {10.1038/nphys1270}
}

@article{Xia2009,
  author  = {Xia, Y. and Qian, D. and Hsieh, D. and Wray, L. and Pal, A. and Lin, H. and Bansil, A. and Grauer, D. and Hor, Y. S. and Cava, R. J. and Hasan, M. Z.},
  title   = {Observation of a large-gap topological-insulator class with a single Dirac cone on the surface},
  journal = {Nature Physics},
  volume  = {5},
  number  = {6},
  pages   = {398--402},
  year    = {2009},
  doi     = {10.1038/nphys1274}
}

\end{document}